\documentclass[conference,10pt]{IEEEtran}
\usepackage[OT1]{fontenc}
\usepackage{amsmath,amssymb}
\usepackage{graphicx}
\usepackage{booktabs}
\usepackage{multirow}
\usepackage{array}
\usepackage{url}
\usepackage{float}
\usepackage{makecell}
\usepackage{cite}

\begin{document}
\flushbottom

\title{\fontsize{22}{26}\selectfont From Detection to Fixing: A Root-Cause-Driven Agentic Repair Framework for RTL Power Side-Channel Leakage\vspace*{0.2cm}}
\author{
\IEEEauthorblockN{Yingjie Xia}
\IEEEauthorblockA{Hangzhou Dianzi University\\
Hangzhou, China}
\and
\IEEEauthorblockN{Hao Tong}
\IEEEauthorblockA{Hangzhou Dianzi University\\
Hangzhou, China}
\and
\IEEEauthorblockN{Li Kuang}
\IEEEauthorblockA{Central South University\\
Changsha, China}
\and
\IEEEauthorblockN{Jiaji He}
\IEEEauthorblockA{Tianjin University\\
Tianjin, China}
\and
\IEEEauthorblockN{Qian Peng}
\IEEEauthorblockA{Central South University\\
Changsha, China}
}

\vspace{-1.0cm}
\maketitle

\begin{abstract}
RTL power side-channel (PSC) leakage assessment can detect leakage weaknesses in chip design, but automated repair from these observations remains limited: leakage observations do not reveal the leakage root cause; large language models (LLMs) still lack the knowledge required for PSC leakage repair; a repair may itself introduce new leakage. To address these limitations, this paper presents a root-cause-driven agentic repair framework for RTL PSC leakage. First, the framework adopts a root-cause localization method based on leakage propagation graph analysis, which traces secret-related paths backward and aggregates leakage observations into repair root causes to reduce area overhead. Second, we build a security rule library for PSC leakage repair from prior studies and repair cases, refine its applicability conditions and constraints through local RTL validation, and use it to guide the planning, repair, and review agents. Finally, we adopt a verification-feedback mechanism that re-checks every repaired design with functional regression, synthesis, and leakage reassessment, iterating until no residual leakage is detected or the iteration budget is exhausted. Across all four evaluated cores, the repaired designs pass whole-core TVLA and occupy 4.4\%–38.9\% less mapped area than the smallest compared TVLA-passing baseline for each core. Through FPGA testing of the repaired AES, the first key byte cannot be recovered by the first-order correlation power analysis (CPA) with 100,000 power traces, showing significant improvement in leakage protection. Our code and data will be made available.
\end{abstract}


\section{Introduction}
Power side-channel (PSC) attacks exploit power variations correlated with sensitive data to infer secret keys, exposing even functionally correct cryptographic implementations to key leakage~\cite{randolph2020psc}. Such leakage, if discovered only after physical implementation or tape-out, may force a costly revisit of RTL design, logic synthesis, and downstream verification. Register-transfer-level (RTL) descriptions, by contrast, retain editable behavioral and structural information and thus allow early modification of sensitive operations and data paths. Integrating RTL-level leakage assessment and repair is therefore important for identifying leakage risks early and reducing later hardening costs.

Prior work has advanced leakage assessment and protection across the hardware design flow. RTL-PSC~\cite{rtlpsc}, PSC-TG~\cite{psctg}, SCA-WAL~\cite{scawal}, and signal-level t-tests~\cite{monitors} enable pre-silicon assessment and localization but do not directly generate repairs. VALIANT~\cite{valiant}, POLARIS~\cite{polaris}, and PoSyn~\cite{posyn} automate protection at the gate level or during synthesis. SCAR~\cite{scar} further localizes leakage to RTL lines and applies Boolean masking, demonstrating source-level repair. However, independently protecting related lines may duplicate countermeasures along a shared sensitive computation and increase area overhead. Large language models also bring opportunities for RTL automation: VeriGen~\cite{verigen} and
AutoChip~\cite{autochip} generate HDL code, RTLFixer~\cite{rtlfixer} fixes syntax errors, and
prompt-based approaches~\cite{hwbugfix} repair hardware security issues. These security-repair approaches primarily analyze RTL structure and logic semantics to identify and correct defects. However, power side-channel leakage is related to key-dependent signal switching during operation. Fixing functional or security defects directly in the code, without accounting for switching activity and secret-related dependencies, cannot fully eliminate power side-channel leakage. Thus, existing automated repair methods for RTL power side-channel leakage have three key limitations.

\textbf{\emph{Limitation 1: Leakage observations cannot be mapped directly and accurately to the root cause.}} Signal-level assessment reports which signals exhibit leakage and when it occurs. However, a secret-dependent intermediate value can propagate through the datapath and produce correlated leakage in multiple registers, combinational logic blocks, and module interfaces, so several observed sites may reflect the same underlying source rather than independent repair targets.  These observations reveal where leakage is detected, not which RTL structure constitutes the root cause to be repaired.

\textbf{\emph{Limitation 2: LLMs lack reliable, design-specific guidance for power side-channel leakage repair.}} Power side-channel leakage comes from how sensitive data affects internal switching. Effective repair therefore requires understanding how switching activity reveals sensitive information. It also requires understanding how a leakage site relates to surrounding RTL operations and data dependencies. Without leakage information and guidance on how leakage propagates, when a strategy applies, and which security constraints must hold, an LLM may generate functionally correct, synthesizable patches that still exhibit leakage.

\textbf{\emph{Limitation 3: A single repair may suppress the original leakage while introducing new leakage problems.}} Code modification can alter where and when sensitive data causes transitions, eliminating original leakage or producing shifted, residual, or new leakage paths. A modification that passes functional and synthesis checks must therefore be re-examined for newly introduced leakage, and this process must iterate until convergence.

In response to the above limitations, we present a root-cause-driven agentic repair framework for RTL power side-channel leakage, which decomposes the repair flow into three agent roles—localization, repair, and verification—whose collaboration is guided by the rule library and verification feedback. First, to locate the root repair site from scattered leakage observations, we propose a root-cause localization method based on leakage propagation graph analysis, where RTL code is mapped onto a leakage propagation graph, then the secret-related paths are traced backward, and the observations are clustered into a few repair root sites according to their shared candidate repair boundaries identified through backward tracing. Second, to generate repair candidates as effectively as possible, we propose an LLM-based repair method guided by a security rule library tailored to PSC leakage repair. This library distills the correspondence among leakage mechanisms, RTL structures, and protection strategies from prior studies and repair cases, refines its applicability conditions and constraints through local validation, and guides the LLM-based agents in planning, repair, and review. Third, to eliminate the possible new leakage from a single repair, we design a verification-feedback iterative repair mechanism that re-runs functional regression, synthesis, and leakage assessment on every repaired design until no residual leakage is detected or the iteration budget is exhausted.

The main contributions of this paper are summarized as follows:
\begin{itemize}
  \item We propose a root-cause localization method based on leakage propagation graph analysis that combines dynamic leakage evidence with the static propagation graph to identify the common source of leakage observations, achieving the conversion from signal-level leakage observations to root-cause-level repair tasks.
  \item We propose an LLM repair method guided by a security rule library tailored to PSC leakage, which distills validated repair knowledge into rules and guides LLM-based agents through planning, repair, and review.
  \item We design a verification-feedback iterative mechanism to complete the detection–repair loop, yielding designs with the smallest area among all TVLA-passing countermeasures; the repaired AES resists first-order CPA on FPGA even with 100,000 traces, and the framework is compatible with multiple LLM backends.
\end{itemize}

\section{Related Work}

\textbf{\emph{Leakage assessment.}} Simulated signal activity supports pre-silicon leakage assessment through Hamming-weight and Hamming-distance power proxies~\cite{paa_book}. RTL-PSC~\cite{rtlpsc} estimates power
characteristics from RTL functional simulation, evaluates leakage with Kullback--Leibler
divergence and attack success rates, and identifies the modules that contribute most to leakage. PSC-TG~\cite{psctg} uses information-flow tracking to identify sensitive intermediate variables and formal verification to generate test patterns for efficient leakage assessment. SCA-WAL~\cite{scawal}
extracts activity traces from RTL or netlist simulations for test-vector leakage assessment (TVLA)~\cite{tvla_methodology} and CPA~\cite{cpa}. Zoni et al.~\cite{monitors} applied
signal-level t-tests to switching activity obtained from post-implementation simulations. While these methods support early assessment, they stop short of generating repairs.

\begin{figure*}[!t]
  \centering
  \includegraphics[width=0.85\textwidth,height=0.4\textheight,keepaspectratio]{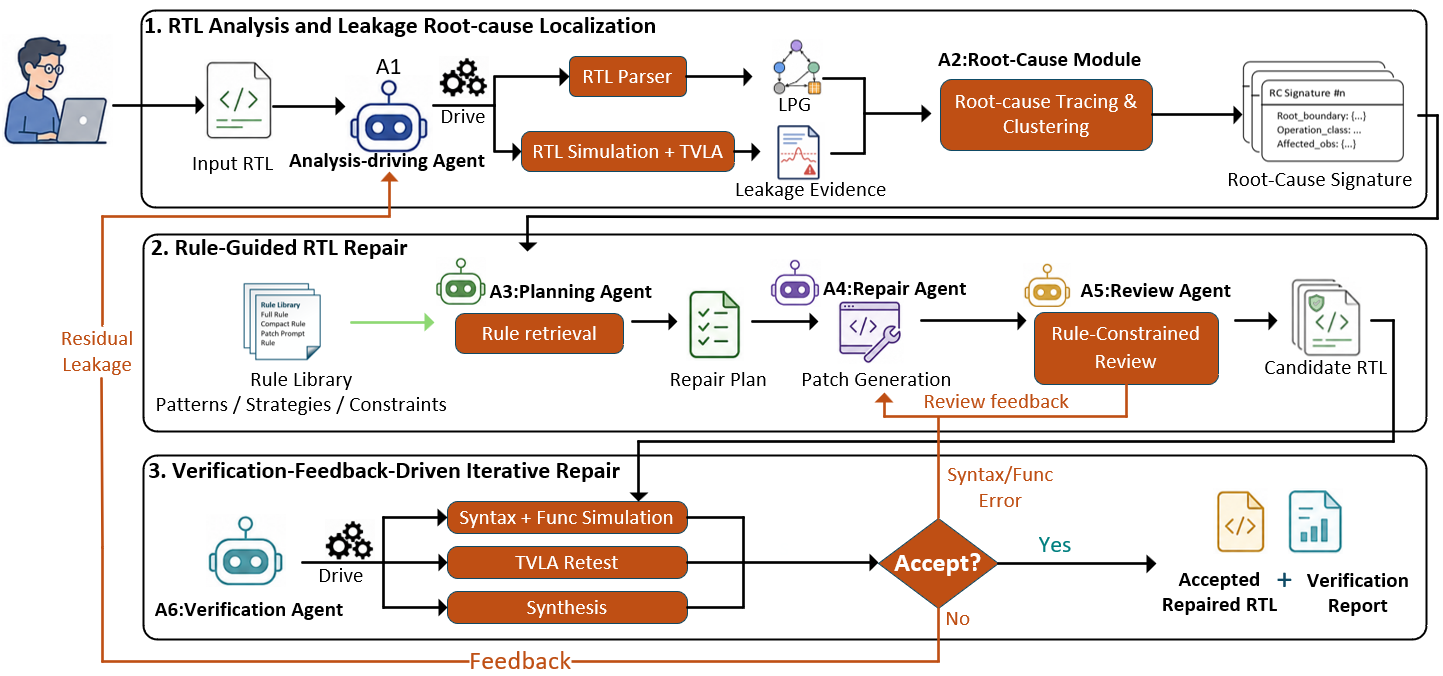}
  \caption{Overview of the framework. A1 orchestrates analysis, the root-cause localization module A2 localizes and clusters root causes, and A3--A6 plan repairs, generate patches, review
patches, and verify candidate RTL, respectively.}
  \label{fig:framework}
\end{figure*}

\textbf{\emph{Gate-level and synthesis-stage protection.}} VALIANT~\cite{valiant} applies tailored masking to leaky nets to control logic and randomness overhead. POLARIS~\cite{polaris} uses a learned model and explainable analysis to guide masking-site selection, while PoSyn~\cite{posyn} incorporates side-channel objectives into standard-cell mapping. These methods automate protection at the gate level or during synthesis rather than through direct RTL editing, so they do not fully exploit the flexibility that direct
RTL modification offers.

\textbf{\emph{RTL source-code repair.}} SCAR~\cite{scar} uses a graph neural network (GNN) to localize leakage to RTL source lines and transforms vulnerable code into Boolean-masked code. This demonstrates the feasibility of automated RTL hardening. However, separately masking related lines may repeatedly protect the same sensitive computation, increasing the modification scope and area overhead. Local transformations must also preserve protection relationships across connected operations. Functional correctness alone does not guarantee leakage suppression across the complete design.

Overall, existing research advances early leakage localization and automated protection, but converting dispersed observations into effective RTL repairs with controlled overhead remains challenging. Our framework targets this gap by combining root-cause localization, rule-guided repair, and iterative verification.

\section{PROPOSED FRAMEWORK}
Fig.~\ref{fig:framework} shows the overall framework, which comprises five agents and one programmatic module: the analysis-driving agent (A1), root-cause module (A2), planning agent (A3), repair agent (A4), review agent (A5), and verification agent (A6).

\subsection{RTL Analysis and Leakage Root-Cause Localization}
At this stage, we trace related leakage observations back to shared, repairable boundaries and treat each boundary as a repair target. The leakage propagation graph (LPG) captures dependencies among the observed signals, while dynamic leakage evidence guides boundary selection. Analysis-driving agent A1 orchestrates static
parsing and dynamic assessment, and the root-cause localization module A2 follows a fixed
program flow and performs localization and clustering based on the graph.

\begin{figure}[!htbp]
  \centering
  \includegraphics[width=0.85\columnwidth]{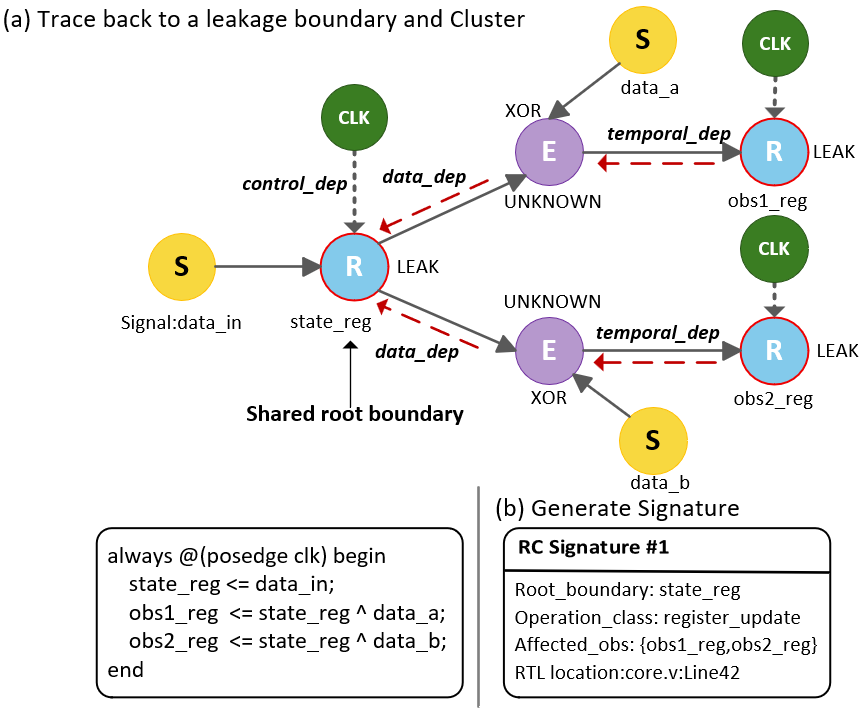}
  \caption{Backward tracing and clustering on a simple RTL example. (a) The leaky
registers \texttt{obs1\_reg} and \texttt{obs2\_reg} trace back to the shared boundary
\texttt{state\_reg} and form one cluster. (b) The resulting root-cause signature.}
  \label{fig:root-tracing}
\end{figure}

\textbf{\textit{Graph construction and leakage annotation.}} We represent the RTL design as
a leakage propagation graph (LPG), $G=(V,E,A)$, which integrates RTL dependencies with dynamic
leakage evidence for root-cause tracing and clustering (Fig.~\ref{fig:root-tracing}(a)). Nodes $V$ represent signals
and register states; edges $E$ capture data, control, cross-cycle, address, and
intermodule dependencies. Attributes $A$ retain RTL locations, operation types, and
security and randomness annotations. Forward taint propagation from designated secret
inputs identifies secret-dependent nodes. Signal-level TVLA evidence is mapped to graph
nodes through hierarchical signal identifiers, associating each observation with its
signal, cycle, and t-statistic. Nodes with valid observations are labeled \texttt{LEAK} when any
cycle-level or overall-activity test yields $|t|>4.5$, and \texttt{NON\_LEAK} otherwise; nodes
without valid observations are labeled \texttt{UNKNOWN}. \texttt{NON\_LEAK} indicates that no significant leakage was detected under the test conditions.

\textbf{\textit{Backward tracing and boundary selection.}} To select a repair boundary, A2 traces backward from secret-dependent LEAK nodes along the dependency edges in the LPG. Specifically, A2 uses a valid \texttt{NON\_LEAK} observation as an empirical stopping point for the current dependency path. It selects the observed \texttt{LEAK} node closest to the \texttt{NON\_LEAK} node on that path as a candidate repair boundary. Tracing continues through \texttt{UNKNOWN} nodes, since the observations there are insufficient to justify stopping. When
tracing reaches a secret input through an unobserved region, A2 retains the repairable
\texttt{LEAK} node closest to that input, excluding the raw key port as a repair target. 

\textbf{\textit{Observation clustering and signature generation.}} Observations traced to
the same candidate boundary are grouped into one repair target. In Fig. \ref{fig:root-tracing}(a), \texttt{obs1\_reg}
and \texttt{obs2\_reg} trace through different XOR nodes to the shared \texttt{state\_reg} boundary, which serves as their common repair target. For each repair target, A2 outputs a root-cause signature containing the boundary, operation type, associated observations, and RTL source location
(Fig. \ref{fig:root-tracing}(b)). The root-cause signature defines a common repair scope for the associated observations, reducing redundant protection along shared dependencies. Recording the source location enables engineers to review the structural basis of each selected repair boundary.

\subsection{Rule-Library Construction and Guided Repair}
We construct the security rule library by drawing on prior studies~\cite{gigerl2023arithmetic,hpc3,hotism,
agmnc,reparaz_consolidate,mangard_masked,prouff_formal,dhooghe2022aes,
share_slicing} and repair cases, with the participation of experienced engineers. For each case, we identify the leakage mechanism and the
corresponding RTL structure, link them to the protection transformation, and extract the
applicability conditions and failure modes of that transformation. The findings are
organized into a unified rule format covering ten leakage categories (Table~\ref{tab:rules}),
which preserves both the protection transformations and the prerequisites for their use.

\begin{table*}[t]
\caption{Overview of repair-rule categories and representative RTL patterns.}
\label{tab:rules}
\centering
\footnotesize
\setlength{\tabcolsep}{10pt}
\renewcommand{\arraystretch}{0.3}
\begin{tabular}{@{} l l l @{}}
\toprule
Rule category & Representative RTL pattern & Key matching condition \\
\midrule
Key-dependent register transitions
  & \texttt{q <= q \^{} key}
  & \makecell[ll]{Unprotected secret-dependent register update} \\
S-box leakage
  & \texttt{y = SBOX[x \^{} key]}
  & \makecell[ll]{Sensitive input enters an unprotected S-box} \\
Secret-dependent control flow
  & \texttt{if (secret) q <= d}
  & \makecell[ll]{Secret controls execution or update events} \\
Secret-dependent addressing
  & \texttt{y = table[secret\_index]}
  & \makecell[ll]{Sensitive data drives a lookup or memory address} \\
Premature share recombination
  & \texttt{tmp = s0 \^{} s1}
  & \makecell[ll]{Shares recombine before an authorized output boundary} \\
Glitch-sensitive logic
  & \makecell[ll]{Shares reconverge in a combinational cone}
  & \makecell[ll]{No verified glitch-resistant gadget protects the cone} \\
Mask reuse
  & \texttt{u = x \^{} m; v = y \^{} m}
  & \makecell[ll]{Reuse violates required mask independence} \\
Mask-domain conversion
  & \texttt{a = (b0 \^{} b1) + m}
  & \makecell[ll]{Conversion exposes an unmasked intermediate} \\
Secret-dependent clock gating
  & \texttt{gclk = clk \& secret\_en}
  & \makecell[ll]{Sensitive data controls clock activity} \\
Unbalanced timing paths
  & \makecell[ll]{\texttt{y = secret?short\_path:}\texttt{long\_path}}
  & \makecell[ll]{Secret selects paths with unequal depth or latency} \\
\bottomrule
\end{tabular}
\par\nobreak
\vspace{4pt}
\begin{minipage}{\textwidth}
\centering
\footnotesize Patterns illustrate candidate risks; applicability also depends on the
rule-specific conditions and protection context.
\end{minipage}
\end{table*}

\textbf{\textit{Rule representation and applicability conditions.}} Each rule comprises a leakage pattern, matching conditions, and one or more candidate repair strategies. Each strategy records applicability conditions, a transformation template, conformance checks, and counterexamples. The conditions cover RTL structure, randomness requirements, and compatibility with subsequent operations. For example, a share-wise XOR rewrite requires valid shares of every sensitive operand and separate propagation through subsequent linear operations. An ordinary downstream S-box requires suitable nonlinear protection instead of reuse of the linear template.

\begin{table*}[t]
\caption{Comparison with existing countermeasures on four cryptographic cores.}
\scriptsize
\setlength{\tabcolsep}{2.5pt}
\centering
\label{tab:area}
\resizebox{\textwidth}{!}{%
\begin{tabular}{@{}lccc|ccc|ccc|ccc@{}}
\toprule
& \multicolumn{3}{c}{AES} & \multicolumn{3}{c}{PRESENT} & \multicolumn{3}{c}{PRINCE}
& \multicolumn{3}{c}{ChaCha} \\
\cmidrule(lr){2-4}\cmidrule(lr){5-7}\cmidrule(lr){8-10}\cmidrule(lr){11-13}
Method & Area (kGE) & Max $|t|$ & SR & Area (kGE) & Max $|t|$ & SR
& Area (kGE) & Max $|t|$ & SR & Area (kGE) & Max $|t|$ & SR \\
\midrule
Original   & 38.574\,(1.000)  & 513.273 & 45\% & 2.143\,(1.000)  & 122.586 & 18\%
           & 13.323\,(1.000) & 624.068 & 7\% & 21.109\,(1.000) & 342.093 & 3\% \\
SCAR-style & \underline{70.896\,(1.838)}  & 3.393   & 0\%  & 14.010\,(6.538) & 11.944  & 8\%
           & \underline{45.621\,(3.424)} & 3.397 & 5\% & \underline{175.476\,(8.313)} & 3.085 & 1\% \\
COMPRESS   & 76.426\,(1.981)  & 3.009   & 0\%  & 17.625\,(8.224) & 2.517   & 6\%
           & 193.533\,(14.526) & 2.673 & 2\% & 984.377\,(46.633) & 3.897 & 0\% \\
COMAR      & 100.794\,(2.613) & 4.724   & 5\%  & 43.275\,(20.194)& 2.865   & 4\%
           & 126.336\,(9.483) & 2.717 & 5\% & 505.398\,(23.942) & 3.426 & 0\% \\
TI         & 127.591\,(3.308) & 3.225   & 0\%  & \underline{13.462\,(6.282)} & 1.979   & 6\%
           & 214.078\,(16.068) & 3.321 & 5\% & 869.690\,(41.200) & 3.087 & 0\% \\
DOM        & 74.446\,(1.930)  & 3.613   & 0\%  & 15.393\,(7.183) & 2.832   & 5\%
           & 143.144\,(10.744) & 3.118 & 2\% & 605.758\,(28.697) & 3.553 & 0\% \\
\textbf{Ours}       & \textbf{64.050\,(1.660)}  & \textbf{3.425}  & \textbf{0\%}
           & \textbf{10.509\,(4.904)}  & \textbf{2.905}  & \textbf{6\%}
           & \textbf{27.871\,(2.092)}  & \textbf{2.451}  & \textbf{3\%} 
           & \textbf{167.703\,(7.945)}  & \textbf{3.953}   & \textbf{0\%} \\
\bottomrule
\end{tabular}%
}
\par\nobreak
\vspace{4pt}
\begin{minipage}{\textwidth}
\footnotesize Notes: Parentheses give area factors relative to the original core. SR denotes the CPA success rate over 100
trials on independent keys. Underlined area values are the second-smallest among the TVLA-passing designs. Area$_{\mathrm{kGE}} = A_{\mathrm{mapped}}/(1000\times A_{\mathrm{NAND2X1})}$,
with $A_{\mathrm{NAND2X1}}=0.798\,\mu\mathrm{m}^2$ in Nangate 45\,nm.
\end{minipage}
\end{table*}

\textbf{\textit{Strategy validation and screening.}} We validate strategies on representative RTL code fragments and their dependencies. Candidate strategies are evaluated through functional checks, TVLA, and synthesis-based area comparison. We recommend functionally correct transformations that suppress measured leakage, subject to their recorded applicability conditions. Failed or incomplete implementations are analyzed to refine prerequisites, record prohibited forms and counterexamples, or exclude unsuitable strategies from recommendation. These local tests support rule construction, while complete-design verification subsequently evaluates each generated patch in context. After validation, the rule library is held fixed throughout the reported repair experiments to prevent case-specific updates during evaluation.

\textbf{\textit{Rule-guided repair.}} Given a root-cause signature, planning agent A3 matches the operation classes, dependency features,
local RTL, and leakage evidence against the patterns to identify the leakage type. The cipher identity is not a matching criterion. As long as the local leakage structure and the security prerequisites are met, the same rule can guide repair in different cores. A3 then
checks strategy prerequisites and produces a plan specifying the selected strategy, repair locations, scope, and constraints. The repair agent (A4) generates the patch, and the review agent (A5) checks its conformance with the rule. Patches that pass review proceed to verification. Those that fail are returned to A4 with feedback identifying the violated constraints.

\subsection{Verification-Feedback-Driven Iterative Repair}
Verification agent A6 runs syntax checking, functional regression, logic synthesis, and
TVLA reassessment under the same test configuration as the original assessment. Candidates that fail syntax or functional checks are diagnosed and returned for patch regeneration. Candidates are accepted only if they pass syntax, functional, and synthesis checks and reduce the number of signals flagged by signal-level TVLA. After rejection, the accepted RTL remains the analysis baseline, while failure diagnostics are fed back to the repair agent. If secret-related residual leakage remains, the framework rebuilds the LPG,
extracts new dynamic evidence, relocalizes root causes, and updates the next repair
task. The loop terminates when no residual leakage is detected within the observation scope or the iteration budget is exhausted. The framework outputs the accepted RTL and a verification report summarizing the accepted repairs and remaining leakage status.

\section{Experimental Evaluation}
\subsection{Experimental Setup}
We evaluate the framework on four cryptographic cores: AES, PRESENT, PRINCE, and ChaCha. AES and PRESENT represent a widely deployed standard block cipher and a lightweight cipher for resource-constrained applications, respectively, while PRINCE and ARX-based ChaCha broaden the coverage of circuit structures. We use GPT-5.5 as the primary LLM backend for the repair experiments.

\textbf{\textit{Experiment 1: Security and Area-Overhead Comparison.}} Across all four cores, we compare our method with
TI~\cite{ti}, DOM~\cite{dom}, COMPRESS~\cite{compress}, COMAR~\cite{comar}, and
SCAR-style~\cite{scar}. The SCAR-style baseline applies Boolean masking to each RTL source line associated with leakage identified by our dynamic analysis. All variants are adapted to the same RTL cores, using author-released gadgets where applicable, and follow the same synthesis and mapping flow with the Nangate 45\,nm standard-cell library.

\textbf{\textit{Experiment 2: Component Effectiveness Validation.}} Across all four cores, we compare the full framework with variants that individually omit root-cause localization, the security rule library, or verification-feedback iteration. We also evaluate an LLM-only baseline that generates patches directly. Each configuration is evaluated in three independent runs, with a maximum of three repair rounds per run. We also run a patch-by-patch revert experiment: starting from each final design repaired by GPT-5.5, we remove one accepted patch at a time and re-run TVLA, to assess the validity of the selected repair boundaries.

\textbf{\textit{Experiment 3: Cross-Model Evaluation.}} We evaluate GPT-5.5, Gemini-3.6-Flash, Claude-Opus-4.8, and DeepSeek-V4-Pro on the four cores, covering closed-source and open-weight models from different vendors. Each model--core combination is evaluated in one independent run with a maximum budget of 10 repair rounds.

\textbf{\textit{Experiment 4: FPGA Power Side-Channel Evaluation.}} To check that the repair survives synthesis, placement, and routing, we measure AES-128 on SAKURA-G. AES is the standard reference for side-channel evaluation, with a mature FPGA flow and CPA model, and is the largest and most hierarchical of the four cores, spanning most of the leakage-relevant datapath structures. We implement the original and repaired designs with a fixed key and random plaintexts, capture 100,000 traces per design with a Tektronix MDO3054 (500 MS/s, 10,000 samples per trace), and run first-order CPA on the 256 first-byte candidates using the Hamming weight of the first-round S-box output.

\subsection{Metrics}
\textbf{\textit{TVLA and Max $|t|$.}} We derive Hamming-weight and Hamming-distance power proxies from simulated signal activity. Following prior RTL leakage assessment~\cite{rtlpsc},~\cite{psctg},~\cite{monitors}, we apply Welch's t-test~\cite{tvla_methodology} between fixed-plaintext and random-plaintext trace groups, with 5,000 traces in each group. Signal-level assessment tests each signal at every clock cycle and over its overall switching activity, with $|t|>4.5$ flagging detected leakage. For whole-core assessment, Max $|t|$ is the maximum absolute t-statistic across sampled cycles of whole-core Hamming-distance traces. A value below 4.5 indicates no significant leakage detected under the evaluated conditions, rather than a proof of security.

\textbf{\textit{MeanPeak.}} MeanPeak summarizes signal-level leakage by averaging each observed signal’s peak absolute t-statistic:
\begin{equation}
\mathrm{MeanPeak} = \frac{1}{N}\sum_{i=1}^{N}\max_{c}|t_{i,c}|,
\end{equation}
where $N$ is the number of observed signals and $t_{i,c}$ is the t-statistic of signal
$i$ at cycle $c$. MeanPeak is a relative metric following the averaging idea in
POLARIS~\cite{polaris}, and it does not enter the TVLA pass/fail decision.

\textbf{\textit{CPA success rate.}} We use the CPA success rate to evaluate attack resistance. For each key hypothesis, CPA
predicts the power of a sensitive intermediate and correlates it with the traces; the byte
is recovered when the correct hypothesis gives the highest correlation. Each RTL-level CPA trial uses
5,000 traces, and under this fixed budget the success rate is the fraction of 100 attacks
over independent keys that recover the target subkey.

\textbf{\textit{Area.}} Mapped cell area is reported in thousand gate equivalents (kGE), normalized by the area of 1,000 NAND2 gates in the target library. The area factor is the ratio of the protected core’s area to that of the original core.

\subsection{Results and Analysis}

\textbf{\textit{1) Security and Area-Overhead Comparison.}} Table~\ref{tab:area} shows that our method achieves the lowest mapped area among the compared TVLA-passing implementations on all four cores. Relative to the next-smallest TVLA-passing design for each core, area savings range from 4.4\% on ChaCha to 38.9\% on PRINCE, showing that the benefit varies across circuit structures. All four repaired designs have Max $|t|$ below 4.5. The evaluated CPA success rate falls to 0\% on AES and ChaCha, while PRESENT and PRINCE retain rates of 6\% and 3\%, respectively. On PRESENT, our method matches COMPRESS and TI in CPA success rate with less area. On PRINCE, COMPRESS and DOM achieve a lower CPA success rate of 2\%, but require substantially more area. These results demonstrate an area advantage over the compared TVLA-passing implementations under the same synthesis and evaluation settings.

\begin{table}[t]
\caption{Ablation study (GPT-5.5; three-repair-round budget). Post-repair leaking-signal
fraction (\%).}
\label{tab:ablation}
\centering
\resizebox{\columnwidth}{!}{%
\setlength{\tabcolsep}{2pt}
\renewcommand{\arraystretch}{1.5}
\begin{tabular}{@{}l r r r r r@{}}
\hline
\textbf{Core} & \textbf{Full} & \textbf{w/o RC} & \textbf{w/o rules} &
\textbf{w/o iter.} & \textbf{LLM-only} \\
\hline
AES (42.718)     & 17.152\,(3/3) & 29.450\,(3/3) & 22.006\,(3/3) & 21.683\,(3/3) &
26.861\,(3/3) \\
PRESENT (72.549) & 4.575\,(3/3)  & 49.020\,(1/3) & 50.980\,(1/3) & 10.784\,(2/3) &
NULL \\
PRINCE (44.186)  & 13.178\,(3/3) & 32.558\,(3/3) & 16.279\,(2/3) & 20.930\,(2/3) &
27.907\,(2/3) \\
ChaCha (21.429)  & 4.592\,(3/3)  & 15.817\,(1/3) & 14.796\,(1/3) & 10.544\,(3/3) &
14.286\,(2/3) \\
\hline
\end{tabular}%
}
\par\nobreak
\vspace{4pt}
\parbox{\columnwidth}{\footnotesize\raggedright Notes: RC: root-cause localization; rules: security rule library; iter.: verification-feedback iteration (w/o iter. performs only one repair pass). LLM-only: no RC, no rules, and no iteration. The
leaking-signal fraction is the number of signals flagged by signal-level TVLA divided by
the fixed number of evaluated signals; each value is averaged over the runs that pass
syntax and functional checks. Core parentheses show pre-repair fractions; cell parentheses show passing runs. NULL:
no passing run.}
\end{table}

\textbf{\textit{2) Component Validation.}} Table~\ref{tab:ablation} shows that the full framework yields the lowest residual
leaking-signal fraction on every cryptographic core and passes functional validation
in all 12 runs. Removing root-cause localization has the largest impact on AES,
PRINCE, and ChaCha, raising the residual fraction by 11.2--19.4 percentage points.
Removing the rule library hurts PRESENT most: its residual fraction rises by 46.4
percentage points and passing runs drop from 3/3 to 1/3. Without root-cause
localization, the LLM may miss dependencies between state updates and downstream
logic, causing functional errors. Disabling iteration raises the residual fraction
by 4.5--7.8 percentage points and leaves 2/3 passing runs on PRESENT and PRINCE.
Root-cause localization is therefore most important on three cores, rule guidance
on PRESENT, and iteration improves both leakage suppression and functional
reliability.

Expert review confirmed that the RTL and dependencies at all 26 accepted targets
match their assigned leakage mechanisms and categories. Patches at 25 targets were
reverted individually, and each reverted design still passed functional and
synthesis checks. Every reversal raised the absolute t-statistic above 4.5 in at
least one observation within the target region, and all responding signals lay on
the related data path. The only exception, ChaCha-01, protects an early output
later rewritten by another patch, so undoing the earlier edit leaves the later
protection in place. Together with the ablation, these results support the validity
and effectiveness of the selected repair boundaries.

\begin{table}[t]
\caption{End-to-end RTL repair across cryptographic cores and LLM backends.}
\label{tab:e2e}
\centering
\resizebox{\columnwidth}{!}{%
\setlength{\tabcolsep}{1.5pt}
\renewcommand{\arraystretch}{1.05}
\begin{tabular}{@{}c c l c c c c c@{}}
\toprule
\makecell{Core} & \makecell{Leaking\\signals} & \makecell{LLM} & \makecell{Rounds} &
\makecell{Root\\causes} & \makecell{MeanPeak} & \makecell{CPA\\SR} &
\makecell{Time/Tokens\\(h/M)} \\
\midrule
\multirow{4}{*}{AES} & \multirow{4}{*}{44}
 & GPT-5.5         & 8 & 12 & 1.029 & 0\%  & 0.73h / 1.110M \\
 &  & Gemini-3.6-Flash & 8 & 12 & 0.917 & 0\%  & 0.48h / 1.368M \\
 &  & Claude-Opus-4.8  & --- & ---  & --- & --- & --- \\
 &  & DeepSeek-V4-Pro  & 8 & 12 & 2.502 & 6\%  & 1.84h / 1.274M \\
\midrule
\multirow{4}{*}{PRESENT} & \multirow{4}{*}{37}
 & GPT-5.5         & 2 & 2 & 3.042 & 6\%  & 0.19h / 0.130M \\
 &  & Gemini-3.6-Flash & 1 & 1 & 3.704 & 8\%  & 0.09h / 0.178M \\
 &  & Claude-Opus-4.8  & 1 & 2 & 3.354 & 7\%  & 0.46h / 0.263M \\
 &  & DeepSeek-V4-Pro  & 3 & 2 & 4.355 & 10\% & 1.74h / 0.255M \\
\midrule
\multirow{4}{*}{PRINCE} & \multirow{4}{*}{19}
 & GPT-5.5         & 3 & 4 & 0.983 & 3\% & 0.25h / 0.224M \\
 &  & Gemini-3.6-Flash & 3 & 3 & 1.057 & 2\% & 0.24h / 0.421M \\
 &  & Claude-Opus-4.8  & 5 & 5 & 2.393 & 4\% & 0.38h / 0.582M \\
 &  & DeepSeek-V4-Pro  & --- & --- & --- & --- & --- \\
\midrule
\multirow{4}{*}{ChaCha} & \multirow{4}{*}{42}
 & GPT-5.5         & 3 & 8 & 0.839 & 0\% & 0.25h / 0.373M \\
 &  & Gemini-3.6-Flash & 2 & 7 & 1.016 & 0\% & 0.15h / 0.462M \\
 &  & Claude-Opus-4.8  & 3 & 6 & 1.783 & 1\% & 0.24h / 0.513M \\
 &  & DeepSeek-V4-Pro  & 3 & 6 & 2.441 & 0\% & 1.93h / 0.457M \\
\bottomrule
\end{tabular}%
}
\par\nobreak
\vspace{4pt}
\begin{minipage}{\columnwidth}
\scriptsize Notes: CPA uses 100 trials. SR denotes success rate. Time is in hours (converted from minutes), and
tokens are in millions (M). ---: not applicable or unsuccessful repair.
\end{minipage}
\end{table}

\textbf{\textit{3) Repair Effectiveness Across LLM Backends.}} Table~\ref{tab:e2e} presents the cross-model repair results. On AES, GPT-5.5 and Gemini-3.6-Flash reduce the CPA success rate from 45\% to 0\%, while Claude-Opus-4.8 fails to reduce the CPA success rate. All four backends reduce the rate from 18\% to 6\%–10\% on PRESENT and from 3\% to 0\%–1\% on ChaCha. On PRINCE, three backends reduce it from 7\% to 2\%–4\%, while DeepSeek-V4-Pro cannot complete repair. Repair time and token consumption are also reported; LLM response speed affects runtime. These results show that the framework supports multiple LLM backends, although repair effectiveness varies across models and cryptographic cores.

\begin{figure}[!t]
  \centering
  \includegraphics[width=\columnwidth]{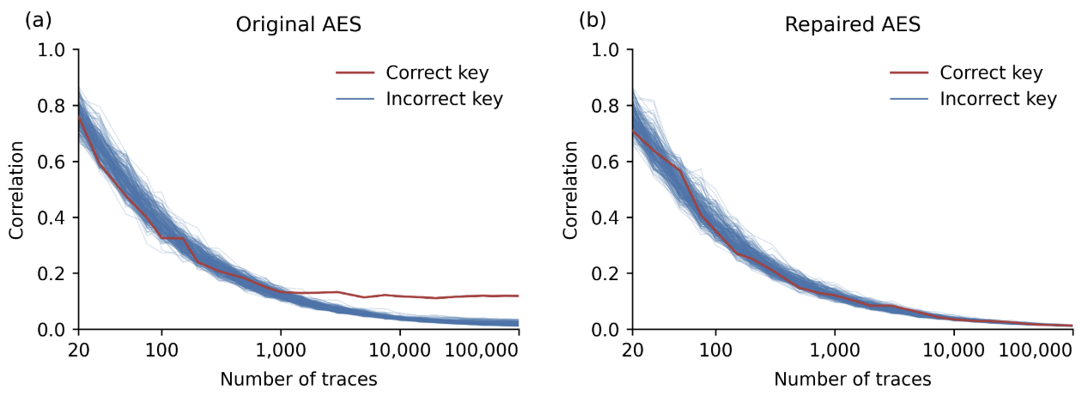}
  \caption{First-order CPA results for the original and repaired AES using power traces captured on an FPGA. (a)~Original; (b)~repaired. The red and blue curves denote the maximum absolute correlation of the correct and incorrect key-byte candidates, respectively, over a logarithmically scaled number of traces.}
  \label{fig:cpa}
\end{figure}

\textbf{\textit{4) FPGA Power Side-Channel Evaluation.}} Fig.~\ref{fig:cpa} shows that the correct key-byte candidate for the original AES becomes distinguishable at approximately 2,000 traces. Its correlation stabilizes as incorrect-candidate correlations decrease, enabling recovery of the target byte. In the repaired design, the correct candidate’s correlation decreases with those of incorrect candidates, without persistent separation. The first key byte is not recovered even with 100,000 traces. At this budget, the correct candidate’s maximum absolute correlation is 0.119 for the original design and 0.013 for the repaired design. Recovery from the original AES confirms exploitable leakage in the captured traces. These measurements provide hardware evidence of improved resistance to the evaluated first-order CPA under the recorded acquisition conditions.

\section{Conclusion}
We present a root-cause-driven agentic repair framework for RTL power side-channel leakage that turns RTL leakage assessment results into code repairs. On all four evaluated cores, the framework achieves the lowest mapped area among the compared TVLA-passing designs, and FPGA measurements further show that the repaired AES is more resistant to the evaluated first-order CPA. Ablation shows that root-cause localization contributes most to reducing residual leakage on AES, PRINCE, and ChaCha, whereas rule guidance is more critical for PRESENT. These results indicate that a framework combining root-cause localization, rule constraints, and verification feedback offers a feasible path to early-stage RTL power side-channel protection. 

In future work, we will study protection schemes for higher-order power side-channel leakage and evaluate their resistance to higher-order attacks.

\clearpage
\IEEEtriggeratref{31}

\end{document}